\documentclass[preprint,12pt]{elsarticle}

\usepackage{amsmath,amssymb}
\usepackage{graphicx}
\usepackage{placeins}
\usepackage{float}
\usepackage{flafter}

\AddToHook{env/figure/begin}{\setlength{\abovecaptionskip}{5pt}}
\usepackage{booktabs}
\usepackage{hyperref}
\hypersetup{hidelinks}
\biboptions{sort&compress}

\journal{Journal of Computational Physics}

\begin{document}

\begin{frontmatter}

\title{Improving physics-informed reconstruction of unsteady flows with time-varying normalization}

\author[inst1,inst2]{Shengbo Li}
\author[inst3]{Yuanjun~Dai\corref{cor1}}
\ead{iankin.dai@ncu.edu.cn}
\author[inst1,inst4]{Dilong~Guo}
\author[inst5]{Dawei Chen}
\author[inst6]{Prasert~Prapamonthon}
\author[inst1]{Zhenxu~Sun\corref{cor1}}
\ead{sunzhenxu@imech.ac.cn}
\cortext[cor1]{\,Corresponding authors.}
% Keep the abstract, keywords, and correspondence note on the title page.
\patchcmd{\pprintMaketitle}{\thispagestyle{pprintTitle}}{\thispagestyle{pprintTitle}\vspace*{-110pt}}{}{}
\patchcmd{\pprintMaketitle}{\vskip18pt}{\vskip9pt}{}{}
\patchcmd{\pprintMaketitle}{\elsauthors\par\vskip10pt}{\elsauthors\par\vskip7pt}{}{}
\patchcmd{\pprintMaketitle}{\elsaddress\par\vskip36pt}{\elsaddress\par\vskip9pt}{}{}
\patchcmd{\pprintMaketitle}{\hrule\vskip12pt}{\hrule\vskip7pt}{}{}
\patchcmd{\pprintMaketitle}{\unvbox\absbox\par\vskip10pt}{\unvbox\absbox\par\vskip6pt}{}{}
\patchcmd{\pprintMaketitle}{\unvbox\keybox\par\vskip10pt}{\unvbox\keybox\par\vskip5pt}{}{}
\patchcmd{\pprintMaketitle}{\hrule\vskip12pt}{\hrule\vskip7pt}{}{}
\patchcmd{\printFirstPageNotes}{\textit{Email addresses:\space}}{}{}{}
\AddToHookNext{cmd/printFirstPageNotes/before}{\enlargethispage{16pt}}

\affiliation[inst1]{organization={Key Laboratory for Mechanics in Fluid Solid Coupling Systems, Institute of Mechanics, Chinese Academy of Sciences},
  citysep={}, city={Beijing},
  postcode={100190},
  country={China}}
\affiliation[inst2]{orp={,\allowbreak}, organization={School of Future Technology, University of Chinese Academy of Sciences},
  citysep={}, city={Beijing},
  postcode={100049},
  country={China}}
\affiliation[inst3]{orp={,\allowbreak}, organization={School of Mathematics and Computer Sciences, Nanchang University},
  citysep={}, city={Nanchang},
  postcode={330031},
  country={China}}
\affiliation[inst4]{orp={,\allowbreak}, organization={School of Engineering Science, University of Chinese Academy of Sciences},
  citysep={}, city={Beijing},
  postcode={100049},
  country={China}}
\affiliation[inst5]{organization={CRRC Qingdao Sifang Co., Ltd.},
  city={Qingdao},
  statesep={}, state={Shandong},
  postcode={266111},
  country={China}}
\affiliation[inst6]{organization={Key Laboratory for Computational Mechanics \& Heat Transfer Applications, Department of Aeronautical Engineering, International Academy of Aviation Industry, King Mongkut's Institute of Technology Ladkrabang},
  citysep={}, city={Bangkok},
  postcode={10520},
  country={Thailand}}

\begin{abstract}
Variable transformation provides a simple yet effective approach to improving
the performance of physics-informed neural networks (PINNs) without incurring
additional computational costs. However, existing methods often rely on fixed
transformations or problem-specific scaling parameters, which may limit their
effectiveness for flows exhibiting pronounced temporal variations. Building on
the global normalization (GN) framework developed in our previous
work~\cite{Xu2025PINNPreprocessing}, we
propose a time-varying normalization (TVN) method for reconstructing unsteady
flows. TVN employs time-varying statistics estimated from sparse observations
to normalize the flow variables and incorporates the temporal derivatives of
the relevant statistics into the transformed governing equations. The proposed
method is evaluated on the Beltrami flow, Lamb--Oseen vortex, and cylinder
flows with decaying and growing inlet velocities. TVN achieves lower relative $L_2$ errors than both the unnormalized baseline and GN
for all evaluated variables. Its advantage over GN is particularly pronounced when field magnitudes are small and generally increases with the degree of temporal variation in the flow. These findings highlight the potential of time-varying
variable transformations for improving the performance of PINNs in unsteady
flow reconstruction.
\end{abstract}


\end{frontmatter}

\section{Introduction}
\label{sec:introduction}

Physics-informed neural networks (PINNs) incorporate prior physical
knowledge, typically formulated as ordinary differential equations or
partial differential equations (PDEs), into the neural network training
process, providing a mesh-free framework for solving forward and
inverse problems~\cite{Raissi2019PINN}.
This framework has attracted considerable attention in fluid mechanics, where
flow dynamics are governed by the Navier--Stokes
equations~\cite{Jin2021NSFnets,Raynaud2022ModalPINN}.
By combining sparse or incomplete measurements with constraints imposed by the governing equations, PINNs provide a means of reconstructing flow fields beyond the available observations. In related work,
Raissi et al. inferred velocity and pressure fields from flow
visualizations~\cite{Raissi2020HFM}. Xu et al. recovered the velocity and
pressure fields of a circular-cylinder wake from incomplete velocity
data~\cite{Xu2023Practical}. Wang et al. used sparse light detection and ranging (LiDAR) data to reconstruct
the time-varying velocity field in a wind turbine wake~\cite{Wang2024WindWake}. Despite these advances, achieving low reconstruction errors throughout the observation interval at a manageable training cost remains challenging for sparsely observed unsteady flows.
This challenge is particularly pronounced for flows exhibiting rapid temporal
evolution or complex spatial variations, as the spectral bias of neural
networks can hinder the learning of high-frequency features~\cite{Ko2025VSPINN}.

Considerable efforts have been made to improve the accuracy and training efficiency of
PINNs. A central concern is the optimization of the composite loss function. Analyses based on
neural tangent kernels have revealed differences in convergence rates among
loss components~\cite{Wang2022NTK}.
To alleviate these difficulties, adaptive weighting methods adjust the relative
contributions of loss terms based on probabilistic models or gradient
statistics~\cite{Xiang2022LossBalance,Maddu2022InverseDirichlet}, while self-adaptive PINNs
introduce trainable weights for individual training points~\cite{McClenny2023Adaptive}.
Beyond loss balancing, the selection of collocation points provides a means of directing
training towards regions requiring greater attention. Residual-based adaptive refinement
concentrates points in regions with large PDE residuals~\cite{Lu2021DeepXDE}, whereas
importance sampling assigns higher sampling probabilities to points with larger loss
values~\cite{Nabian2021Importance}. Subsequent methods dynamically update the sampling
distribution or retain high-residual points as training
progresses~\cite{Wu2023Sampling,Daw2023R3}. The manner in which physical constraints are
imposed has also been explored. Gradient-enhanced PINNs incorporate derivatives of the PDE
residual into the loss function~\cite{Yu2022GPINN}, while hp-VPINNs employ a variational
formulation with polynomial test functions defined over individual
subdomains~\cite{Kharazmi2021hpVPINN}. Coupled automatic and numerical differentiation
provides an alternative approach to evaluating PDE residuals~\cite{Chiu2022CANPINN}, and
hard-constraint formulations allow prescribed conditions to be satisfied directly through
the solution representation~\cite{Sun2020HardConstraints,Berrone2023Dirichlet}. Improvements
in network representations have been pursued through adaptive activation functions and
multiscale Fourier features~\cite{Jagtap2020Activation,Wang2021Fourier}, as well as
convolutional architectures for irregular spatial domains and convolutional-recurrent
networks for time-dependent PDEs~\cite{Gao2021PhyGeoNet,Ren2022PhyCRNet}. Domain
decomposition offers a means of approximating solutions using multiple networks assigned to
different subdomains. Conservative PINNs enforce flux continuity across spatial
interfaces~\cite{Jagtap2020CPINN}, while extended physics-informed neural networks (XPINNs) extend the decomposition to more general
space--time partitions~\cite{Jagtap2020XPINN}. Parallel formulations have also been
developed for time-dependent PDEs using the Parareal algorithm~\cite{Meng2020PPINN} and for
inverse flow problems using overlapping space--time subdomains~\cite{Xu2023STPINN}.

Variable transformations provide a complementary approach to improving PINN training by
modifying the representation of physical variables, which can alter the relative
contributions of data errors and the numerical scales of governing-equation residuals,
thereby affecting the optimization process. Among these approaches, variable linear
transformation PINNs (VLT-PINNs) transform dependent variables, independent variables, and
physical parameters, with scaling factors determined partly by physical intuition based on the characteristics of thin-layer flows~\cite{Wu2024VLT}. Focusing on the scaling of independent
variables, variable-scaling PINNs (VS-PINNs) improve the learning of PDE solutions
exhibiting stiff behavior or high-frequency features~\cite{Ko2025VSPINN}. Hierarchically
normalized PINNs (hnPINNs) combine nondimensionalization with additional output scaling to
regulate gradient magnitudes and improve training performance~\cite{LeDuc2024hnPINN}. These
methods, however, involve problem-dependent scaling factors that may require preliminary numerical tests to determine.
For flow reconstruction from sparse observations, our previous work proposed a
simple and efficient global normalization (GN) framework in which the input and output variables
are normalized using the statistical characteristics of the training data,
together with a consistent transformation of the governing
equations~\cite{Xu2025PINNPreprocessing}. For
unsteady flows, the characteristics of flow-field variables may vary considerably over time,
which may limit the effectiveness of fixed transformations. Zong et al.~\cite{Zong2023Parabolic} also explored time-dependent scaling for an advection–dispersion problem, but their approach relies on an analytical estimate of the solution’s decay behavior.
Building on our previous normalization framework, we propose a time-varying
normalization (TVN) method for reconstructing unsteady flows from spatially
sparse observations. Instead of using fixed global statistics, TVN employs
time-dependent means and standard deviations estimated from the available
observations to normalize individual flow variables. The temporal derivatives
of the relevant statistics are incorporated into the transformed
Navier--Stokes equations to maintain consistency with the original governing
equations. Through a series of numerical experiments, we evaluate the
effectiveness of TVN and examine how its benefits over GN change as temporal
variations in the flow field become more pronounced.

The remainder of this paper is organized as follows.
Section~\ref{sec:method} introduces the methodology,
including a brief overview of PINNs and the formulations
of GN and the proposed TVN method.
Section~\ref{sec:results} presents numerical results for
a series of unsteady flow problems, illustrating the
advantages of TVN over the existing formulations in
flow reconstruction.
Section~\ref{sec:cross-case-discussion} further discusses
the underlying mechanisms of TVN. Finally, we 
summarize our conclusions in Section~\ref{sec:conclusions}.

% Adjust only the displayed-equation gaps in this part of the method.
\begingroup
\setlength{\abovedisplayskip}{5pt plus 2pt minus 1pt}
\setlength{\belowdisplayskip}{5pt plus 2pt minus 1pt}
\setlength{\belowdisplayshortskip}{4pt plus 2pt minus 1pt}

\section{Method}
\label{sec:method}

\subsection{Physics-informed neural networks}
\label{sec:Physics-informed neural networks}

PINNs approximate solutions of PDEs by penalizing the equation residuals during network training. To formalize this setting, we consider a system of time-dependent PDEs on a spatial domain
$\Omega$ over the time interval $[0,T]$:
\begin{equation}
	\begin{aligned}
		\mathcal{F}[\mathbf{q};\boldsymbol{\lambda}](\mathbf{x},t)
		&= \mathbf{0},
		&& (\mathbf{x},t)\in\Omega\times(0,T],\\
		\mathcal{I}[\mathbf{q}](\mathbf{x},0)
		&= \mathbf{g}_0(\mathbf{x}),
		&& \mathbf{x}\in\Omega,\\
		\mathcal{B}[\mathbf{q}](\mathbf{x},t)
		&= \mathbf{g}_b(\mathbf{x},t),
		&& (\mathbf{x},t)\in\partial\Omega\times(0,T],
	\end{aligned}
	\label{eq:pinn-problem}
\end{equation}
where $\mathbf{q}(\mathbf{x},t)$ denotes the vector of unknown
field variables. The operator $\mathcal{F}$ represents
the governing equations, and $\boldsymbol{\lambda}$ denotes
the physical parameters appearing in these equations.
The operators $\mathcal{I}$ and $\mathcal{B}$ specify the
initial and boundary conditions, respectively, with prescribed
values $\mathbf{g}_0$ and $\mathbf{g}_b$.

In PINNs, the unknown solution $\mathbf{q}(\mathbf{x},t)$ is approximated by a neural network $\mathbf{q}_{\boldsymbol{\theta}}(\mathbf{x},t)$, which takes spatial and temporal coordinates as inputs and predicts the
corresponding field variables. The trainable parameters
$\boldsymbol{\theta}$ comprise the network weights and biases.
Derivatives of the network outputs with respect to the input coordinates are computed using automatic differentiation~\cite{Baydin2018AD}, which applies the chain rule to the operations in the network. These derivatives, together with the predicted fields, are used to evaluate the governing-equation residual
$\mathcal{F}[\mathbf{q}_{\boldsymbol{\theta}};\boldsymbol{\lambda}]$. For the incompressible Navier--Stokes equations, the residual consists of the momentum and continuity components,

\begin{equation}
	\begin{aligned}
		\mathbf{r}_{m}
		&=
		\frac{\partial \mathbf{u}_{\boldsymbol{\theta}}}{\partial t}
		+
		(\mathbf{u}_{\boldsymbol{\theta}}\cdot\nabla)
		\mathbf{u}_{\boldsymbol{\theta}}
		+
		\frac{1}{\rho}\nabla p_{\boldsymbol{\theta}}
		-
		\nu\nabla^2\mathbf{u}_{\boldsymbol{\theta}},\\
		r_c
		&=
		\nabla\cdot\mathbf{u}_{\boldsymbol{\theta}},
	\end{aligned}
	\label{eq:ns-residuals}
\end{equation}
where $\mathbf{u}_{\boldsymbol{\theta}}$ and
$p_{\boldsymbol{\theta}}$ are the predicted velocity and
pressure, respectively, and $\rho$ and $\nu$ are the fluid
density and kinematic viscosity.

The training objective combines the fit to available data with a
penalty on the PDE residuals,
\begin{equation}
	\begin{aligned}
		\mathcal{L}
		&= w_d\mathcal{L}_{\mathrm{data}}
		+ w_f\mathcal{L}_{\mathrm{PDE}},\\
		\mathcal{L}_{\mathrm{data}}
		&=
		\frac{1}{N_d}\sum_{m=1}^{N_d}
		\left\|
		\mathbf{q}_{\boldsymbol{\theta}}(\mathbf{x}_m^d,t_m^d)
		- \mathbf{q}_m^d
		\right\|_2^2,\\
		\mathcal{L}_{\mathrm{PDE}}
		&=
		\frac{1}{N_r}\sum_{\ell=1}^{N_r}
		\left[
		\left\|\mathbf{r}_m(\mathbf{x}_\ell^r,t_\ell^r)\right\|_2^2
		+ \left|r_c(\mathbf{x}_\ell^r,t_\ell^r)\right|^2
		\right],
	\end{aligned}
	\label{eq:pinn-loss}
\end{equation}
where $w_d$ and $w_f$ are the loss weights, and $N_d$ and $N_r$ denote the numbers of observation data points and collocation points, respectively. The targets $\mathbf{q}_m^d$ are observed field values collected at fixed spatial locations over time. The PDE loss evaluates the residuals at the collocation points $(\mathbf{x}_\ell^r,t_\ell^r)$, where no target field values are required.
Training proceeds by minimizing $\mathcal{L}$ with respect
to the network parameters $\boldsymbol{\theta}$ using
gradient-based optimization~\cite{kingma2015adam,Liu1989LBFGS}. For inverse problems involving parameter identification, unknown components of
$\boldsymbol{\lambda}$ can also be included in the trainable parameter set and optimized jointly with
$\boldsymbol{\theta}$.

\subsection{Global normalization and transformed governing equations}
\label{sec:transformed-equations}

Normalization is a widely used preprocessing strategy in machine learning, which scales variables to comparable magnitudes and can facilitate neural network training. In PINNs, however, normalization also requires consistent treatment of the governing equations. Since PDE residuals are constructed from derivatives of the network outputs, scaling the input coordinates and output variables changes the derivative terms. These transformations must therefore be incorporated into the governing equations when evaluating the PDE residuals.

In our previous work, a normalization-based preprocessing method for PINNs was proposed~\cite{Xu2025PINNPreprocessing}. By consistently transforming the input and output data together with the governing equations, the method improved flow-field reconstruction accuracy. Here, we first present the GN formulation as a reference for TVN in Section~\ref{sec:time-varying normalization}.
For a $d$-dimensional incompressible flow, let
$\mathbf q=(u_1,\ldots,u_d,p)^{\mathsf T}$ denote the vector of physical
field variables. The indices $j=1,\ldots,d$ and $k=1,\ldots,d+1$ label
the spatial coordinates and the components of $\mathbf q$, respectively.
The normalized coordinates and field variables are defined as
\begin{equation}
\hat{x}_j=\frac{x_j-\mu_{x_j}}{s_{x_j}},\qquad
\hat{t}=\frac{t-\mu_t}{s_t},\qquad
\hat{q}_k=\frac{q_k-\mu_{q_k}}{s_{q_k}},
\label{eq:global-normalization}
\end{equation}
where $\mu_a$ and $s_a$ denote the mean and standard deviation
of variable $a$, respectively. The normalization statistics
are computed from the observations and remain fixed
throughout training.
The network maps normalized coordinates to normalized
field variables, and the predicted fields can be transformed
back to their physical values using the corresponding
inverse transformation, as shown in Fig.~\ref{fig:gn-tvn-architecture}(a).

\begin{figure}[!htbp]
\centering
\includegraphics[width=\textwidth,trim=0 3bp 0 0,clip]{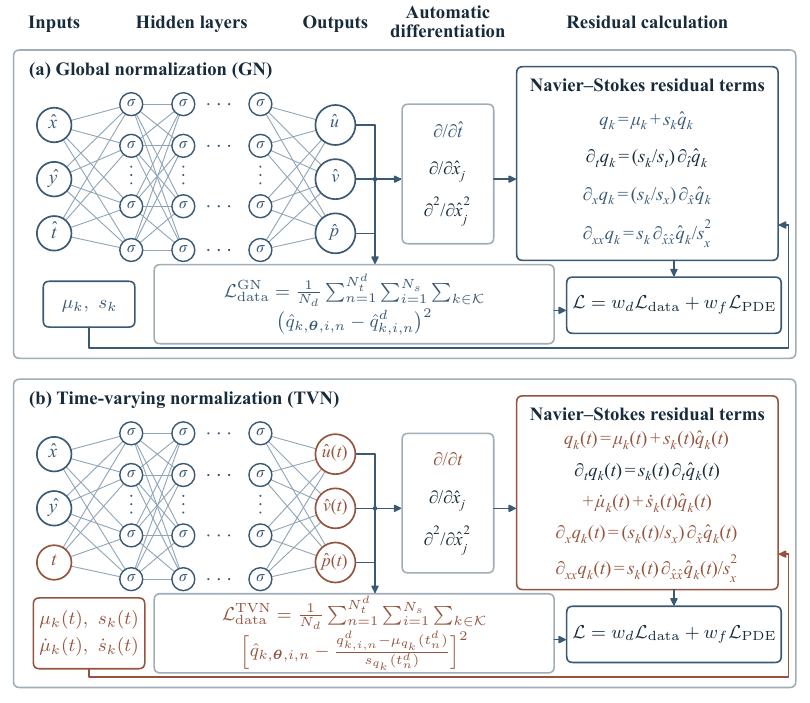}
\caption{Comparison of (a) global normalization (GN) and (b) time-varying normalization (TVN) for PINN-based reconstruction of two-dimensional unsteady incompressible flow. $\sigma$ denotes the activation function. The caret symbol \textasciicircum{} denotes normalized variables.}
\label{fig:gn-tvn-architecture}
\end{figure}

The derivatives of the normalized network outputs with
respect to the normalized coordinates are computed using
automatic differentiation, and the chain rule is applied
to obtain the corresponding derivatives in physical
coordinates and time. Substituting these derivatives and the inverse transformations of the field
variables into Eq.~\eqref{eq:ns-residuals} yields the momentum and
continuity residuals, where $s$ labels the momentum component and $j$
is the spatial summation index.

\begin{equation}
\begin{aligned}
r_{m,s}
&= \frac{s_{u_s}}{s_t}
   \frac{\partial\hat{u}_{s,\boldsymbol{\theta}}}{\partial\hat{t}}
   + \sum_{j=1}^{d}
   \left(\mu_{u_j}+s_{u_j}\hat{u}_{j,\boldsymbol{\theta}}\right)
   \frac{s_{u_s}}{s_{x_j}}
   \frac{\partial\hat{u}_{s,\boldsymbol{\theta}}}{\partial\hat{x}_j}
\\
&\quad + \frac{s_p}{\rho s_{x_s}}
   \frac{\partial\hat{p}_{\boldsymbol{\theta}}}{\partial\hat{x}_s}
   - \nu s_{u_s}\sum_{j=1}^{d}\frac{1}{s_{x_j}^{2}}
   \frac{\partial^2\hat{u}_{s,\boldsymbol{\theta}}}{\partial\hat{x}_j^2},
   \qquad s=1,\ldots,d,\\
r_c
&= \sum_{j=1}^{d}\frac{s_{u_j}}{s_{x_j}}
   \frac{\partial\hat{u}_{j,\boldsymbol{\theta}}}{\partial\hat{x}_j}.
\end{aligned}
\label{eq:normalized-ns-residuals}
\end{equation}
\endgroup

The resulting expressions represent the original
momentum and continuity residuals in terms of the
normalized variables. They are algebraically
equivalent to those evaluated using the recovered
physical fields and therefore retain the original
physical scaling. 
The data loss is evaluated using normalized predictions and
observations. Substituting the normalization transformation
into the squared error gives
\begin{equation}
\begin{aligned}
\mathcal{L}_{\mathrm{data}}^{\mathrm{GN}}
&= \frac{1}{N_d}
\sum_{n=1}^{N_t^d}\sum_{i=1}^{N_s}\sum_{k\in\mathcal{K}}
\,\left(\hat{q}_{k,\boldsymbol{\theta},i,n}-\hat{q}_{k,i,n}^{d}\right)^2
\\
&= \frac{1}{N_d}
\sum_{n=1}^{N_t^d}\sum_{i=1}^{N_s}\sum_{k\in\mathcal{K}}
\frac{\left(q_{k,\boldsymbol{\theta},i,n}
-q_{k,i,n}^{d}\right)^2}{s_{q_k}^{2}},\\
\mathcal{L}^{\mathrm{GN}}
&= w_d\mathcal{L}_{\mathrm{data}}^{\mathrm{GN}}
+w_f\mathcal{L}_{\mathrm{PDE}},
\end{aligned}
\label{eq:global-loss}
\end{equation}
where $i$ and $n$ index the observation locations and times, respectively.
At the corresponding point, $q_{k,\boldsymbol{\theta},i,n}$ and $q_{k,i,n}^{d}$
are the predicted and observed physical values of component $k$, respectively,
and hats denote their normalized counterparts. $N_s$ and $N_t^d$ count the
observation locations and times, with $N_d=N_sN_t^d$, and $\mathcal{K}$ is the
set of observed component indices.
Equation~\eqref{eq:global-loss} shows that evaluating the
data loss in normalized variables is equivalent to
assigning an inverse-square factor $s_{q_k}^{-2}$ to the
squared physical error of each field component. Thus,
output normalization implicitly introduces component-wise
weights into the data loss, in addition to the explicit
weights $w_d$ and $w_f$ that balance the data and PDE loss
terms.

\subsection{Time-varying normalization}
\label{sec:time-varying normalization}
Rapid temporal variations in flow fields occur in various engineering
applications. For example, rapid start-up of centrifugal pumps can cause
substantial changes in flow rate and pressure~\cite{Duplaa2010Pump}, while
wind gusts can induce transient changes in the inflow and wake dynamics
of wind turbines~\cite{Berger2022Gusts}. In experimental and engineering
settings, such flows are often monitored using sensors at a limited
number of spatial locations, providing spatially sparse but temporally
dense measurements for flow-field reconstruction~\cite{Mousavi2025Reconstruction}.
Under such transient conditions, the statistical characteristics of
field variables may vary considerably over time, and GN with fixed statistics may not adequately account for these
temporal variations. We therefore introduce TVN, in which the normalization statistics of each field variable are
calculated separately at each time instant using the available observations.

In TVN, the spatial coordinates retain the global Z-score
normalization defined in Eq.~\eqref{eq:global-normalization},
whereas physical time is used directly as a network input
without normalization, as shown in Fig.~\ref{fig:gn-tvn-architecture}(b).
For each field variable, its mean and
standard deviation are calculated independently at each
time instant from the available measurements at fixed
sensor locations. The resulting time-dependent statistics
are then applied uniformly across the spatial domain to
normalize the corresponding field variable. The
corresponding transformations are defined as
\begin{equation}
\hat{q}_k(\hat{\mathbf{x}},t)=\frac{q_k(\mathbf{x},t)-\mu_{q_k}(t)}{s_{q_k}(t)},
\qquad
q_{k,\boldsymbol{\theta}}(\mathbf{x},t)
=\mu_{q_k}(t)+s_{q_k}(t)\hat{q}_{k,\boldsymbol{\theta}}(\hat{\mathbf{x}},t),
\label{eq:tvn-normalization}
\end{equation}
where $\mu_{q_k}(t)$ and $s_{q_k}(t)$ denote the mean and
standard deviation of the available observations of the
$k$-th field component at time $t$, respectively.

Since the normalization mean and scale depend on time,
the temporal derivatives of the recovered physical fields
differ from those obtained under GN.
Applying the chain rule to the inverse transformation in
Eq.~\eqref{eq:tvn-normalization} and substituting the
resulting derivatives into the incompressible
Navier--Stokes equations yields the momentum and
continuity residuals:
\begin{equation}
\begin{aligned}
r_{m,s}^{\mathrm{TVN}}
&= \frac{\mathrm{d}\mu_{u_s}}{\mathrm{d}t}
   + \frac{\mathrm{d}s_{u_s}}{\mathrm{d}t}\hat{u}_{s,\boldsymbol{\theta}}
   + s_{u_s}(t)\frac{\partial\hat{u}_{s,\boldsymbol{\theta}}}{\partial t}
\\
&\quad + \sum_{j=1}^{d}
   \left(\mu_{u_j}(t)+s_{u_j}(t)\hat{u}_{j,\boldsymbol{\theta}}\right)
   \frac{s_{u_s}(t)}{s_{x_j}}
   \frac{\partial\hat{u}_{s,\boldsymbol{\theta}}}{\partial\hat{x}_j}
\\
&\quad + \frac{s_p(t)}{\rho s_{x_s}}
   \frac{\partial\hat{p}_{\boldsymbol{\theta}}}{\partial\hat{x}_s}
   - \nu s_{u_s}(t)\sum_{j=1}^{d}\frac{1}{s_{x_j}^{2}}
   \frac{\partial^2\hat{u}_{s,\boldsymbol{\theta}}}{\partial\hat{x}_j^2},
   \qquad s=1,\ldots,d,\\
r_c^{\mathrm{TVN}}
&= \sum_{j=1}^{d}\frac{s_{u_j}(t)}{s_{x_j}}
   \frac{\partial\hat{u}_{j,\boldsymbol{\theta}}}{\partial\hat{x}_j}.
\end{aligned}
\label{eq:tvn-ns-residual}
\end{equation}

Compared with the GN formulation in
Eq.~\eqref{eq:normalized-ns-residuals}, TVN introduces two
additional terms into the temporal derivative of the
velocity field, arising from the time dependence of the
normalization mean and scale. The spatial derivative
terms retain the same form, with the normalization
statistics evaluated separately at each time instant.
The temporal derivatives of the normalization statistics
are estimated numerically, as detailed in
\ref{app:statistics}.
The normalization statistics and their derivatives
are used as fixed coefficients in the transformed
residuals during training. Their fitting and
differentiation are thus performed once during
preprocessing.

The data loss is evaluated using normalized predictions
and observations. Applying the time-dependent normalization
to both gives
\begin{equation}
\begin{aligned}
\mathcal{L}_{\mathrm{data}}^{\mathrm{TVN}}
&= \frac{1}{N_d}
\sum_{n=1}^{N_t^d}\sum_{i=1}^{N_s}\sum_{k\in\mathcal{K}}
\,\left[\hat{q}_{k,\boldsymbol{\theta},i,n}
-\frac{q_{k,i,n}^{d}-\mu_{q_k}(t_n^d)}{s_{q_k}(t_n^d)}\right]^2
\\
&= \frac{1}{N_d}
\sum_{n=1}^{N_t^d}\sum_{i=1}^{N_s}\sum_{k\in\mathcal{K}}
\frac{\left(q_{k,\boldsymbol{\theta},i,n}
-q_{k,i,n}^{d}\right)^2}{s_{q_k}^{2}(t_n^d)},
\end{aligned}
\label{eq:tvn-data-loss}
\end{equation}
where $t_n^d$ denotes the $n$-th observation time.
Equation~\eqref{eq:tvn-data-loss} shows that TVN introduces a
time-dependent inverse-square factor $s_{q_k}^{-2}(t_n^d)$ for the
squared physical error of each field component. Unlike GN, the
normalization scales in TVN vary with time, making the implicit
weights assigned to data errors dependent on both the field
component and observation time.

\section{Results and discussion}
\label{sec:results}

In this section, a series of numerical experiments is conducted to evaluate the reconstruction performance of the proposed TVN method for unsteady flows, particularly those exhibiting pronounced temporal variations. The proposed method is compared with two reference formulations: the standard PINN without normalization (Baseline) and GN. The study first considers two analytical benchmark flows, namely, the Beltrami flow and the Lamb–Oseen vortex. Subsequently, the investigation is extended to more complex, externally driven cylinder flows with inlet velocities that increase or decrease over time. Finally, the inlet-velocity variation parameter is systematically varied to investigate the improvement achieved by TVN over GN under different degrees of temporal variation.

For a fair comparison, the network architecture, initialization,
and optimization settings are kept consistent among the three
formulations within each test case. Detailed training
configurations are provided in \ref{app:training}. The observation
and reference data are sampled at intervals of $\Delta t=0.002$
in all cases.
The reconstruction accuracy is evaluated using the time-averaged
relative $L_2$ error~\cite{williams2026deeponets}. For a field component $q_k$,
the instantaneous relative $L_2$ error at time $t_n^e$ and its time average
are defined as
\begin{equation}
	e_{L_2,k}(t_n^e)
	=
	\frac{
		\left\|
		q_{k,\boldsymbol{\theta}}(\cdot,t_n^e)
		-
		q_k^{\mathrm{ref}}(\cdot,t_n^e)
		\right\|_2
	}{
		\left\|
		q_k^{\mathrm{ref}}(\cdot,t_n^e)
		\right\|_2
	},
	\qquad
	\overline{e}_{L_2,k}
	=
	\frac{1}{N_t^e}
	\sum_{n=1}^{N_t^e} e_{L_2,k}(t_n^e),
	\label{eq:relative-error}
\end{equation}
where $q_k^{\mathrm{ref}}$ denotes the reference field and $N_t^e$
is the number of evaluated time instants.

\subsection{Basic flow cases}
\label{sec:basic-flows}

\subsubsection{Beltrami flow}

We first consider a three-dimensional unsteady Beltrami flow governed by the incompressible Navier--Stokes
equations~\cite{Ethier1994Beltrami}. This flow is characterized by the alignment of velocity and vorticity, satisfying $\nabla\times\mathbf{u}=\mathbf{u}$. Moreover, the solution exhibits a separable space--time structure, with an exponentially decaying temporal dependence. This case therefore examines the effectiveness of TVN in handling temporal amplitude variations. The corresponding exact expressions for the velocity and pressure fields are given as follows:\pagebreak[4]
\begin{equation}
	\begin{aligned}
		\mathbf{u}(\mathbf{x},t)
		&=
		-e^{-t}
		\begin{pmatrix}
			e^x\sin(y+z)+e^z\cos(x+y) \\
			e^y\sin(z+x)+e^x\cos(y+z) \\
			e^z\sin(x+y)+e^y\cos(z+x)
		\end{pmatrix},
		\\
		p(\mathbf{x},t)
		&=
		-\frac{1}{2}\,
		\mathbf{u}(\mathbf{x},t)\cdot
		\mathbf{u}(\mathbf{x},t),
	\end{aligned}
	\label{eq:beltrami-solution}
\end{equation}
where $\mathbf{x}=(x,y,z)$ and $\mathbf{u}=(u,v,w)$ denote the
spatial coordinates and velocity, respectively.
The nondimensional solution is evaluated on the spatial domain
$\Omega=[-1,1]^3$ over the time interval $t\in[0,2.5]$.
The Reynolds number is set to $Re=1$. At each time instant, the observation and evaluation data are sampled on \(5\times5\times5\) and \(20\times20\times20\) spatial grids, respectively.

\begin{figure}[!b]
\centering
\includegraphics[width=\textwidth,trim=0 7bp 0 6bp,clip]{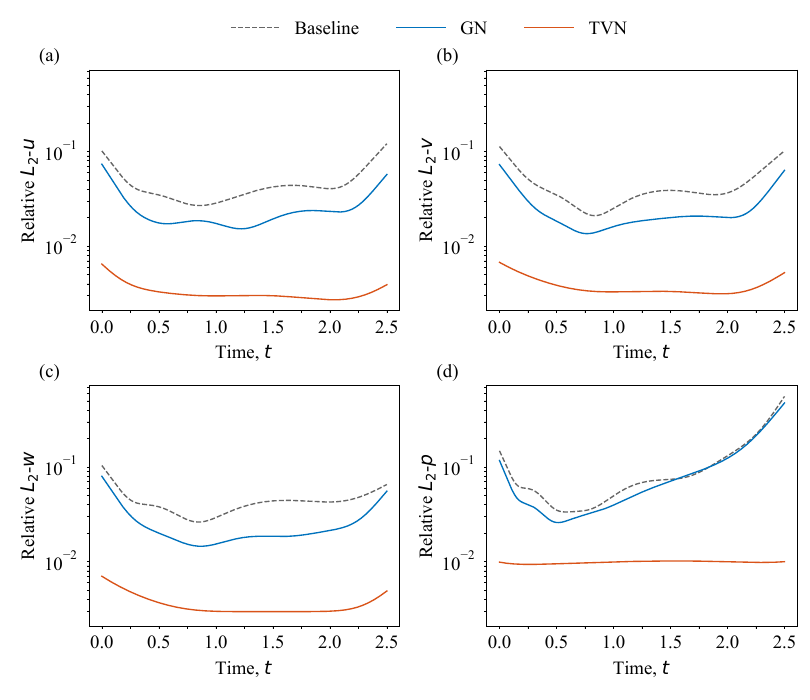}
\caption{Instantaneous relative $L_2$ errors for the Beltrami flow: (a) $u$, (b) $v$, (c) $w$ and (d) $p$.
}
\label{fig:beltrami-errors}
\end{figure}

Figure~\ref{fig:beltrami-errors} presents the instantaneous relative
$L_2$ errors of the three velocity components and pressure.
GN reduces
the velocity reconstruction errors compared with Baseline, while TVN
achieves further improvements throughout the time interval. For pressure,
however, GN provides limited improvement, with the error increasing at
later times, whereas TVN maintains consistently low errors. As the
reference pressure decays as $e^{-2t}$, its decreasing magnitude amplifies
the relative error unless the absolute reconstruction error decreases at
a comparable rate.

\FloatBarrier

\subsubsection{Lamb--Oseen vortex}

The two-dimensional Lamb--Oseen vortex undergoes
viscous diffusion in the absence of external forcing,
causing its initially finite core to broaden and its
azimuthal velocity to decrease over time. With
$r=(x^2+y^2)^{1/2}$ and $a^2(t)=a_0^2+4\nu t$, the azimuthal velocity
and the Cartesian velocity components are
\begin{equation}
	v_\theta(r,t)=\frac{\Gamma}{2\pi r}
	\left[1-\exp\left(-\frac{r^2}{a^2(t)}\right)\right],
	\qquad
	\begin{pmatrix}u\\v\end{pmatrix}
	=\frac{v_\theta(r,t)}{r}\begin{pmatrix}-y\\x\end{pmatrix}.
	\label{eq:oseen-velocity}
\end{equation}

Integrating the radial momentum equation gives the pressure field
\begin{equation}
	p(r,t)=-\rho\int_r^\infty\frac{v_\theta^2(s,t)}{s}\,\mathrm{d}s,
	\qquad p(\infty,t)=0,
	\label{eq:oseen-pressure}
\end{equation}
where $s$ is the radial integration variable,
$\Gamma$ is the circulation, and $a_0$ is the
initial core radius.
The nondimensional reference fields are generated with
$\Gamma=2\pi$, $a_0=0.3$, $\nu=0.05$, and $\rho=1$. Reconstruction is performed
over $[0.1,0.8]^2$ for $t\in[0,3]$. At each time instant, observations are collected at 100 uniformly distributed points, and evaluation is performed on a $101\times101$ spatial grid. Unlike in the Beltrami flow,
viscous diffusion in the Lamb--Oseen vortex alters the spatial velocity
distribution rather than merely its amplitude.

\begin{figure}[!htbp]
\centering
\includegraphics[width=\textwidth,trim=0 12bp 0 6bp,clip]{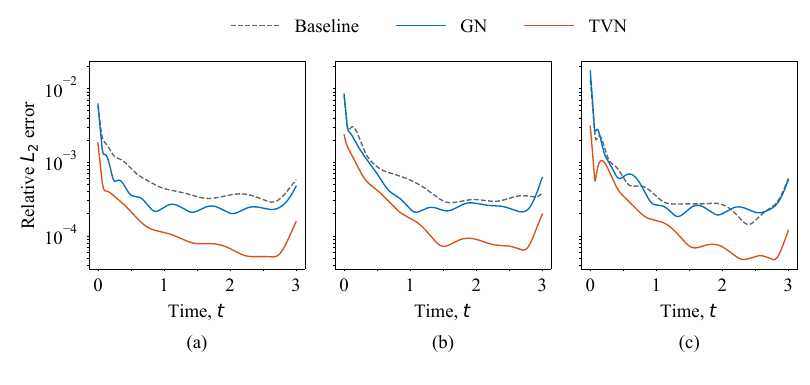}
\caption{Instantaneous relative $L_2$ errors for the Lamb--Oseen vortex, shown for $u$, $v$ and $p$ from left to right.}
\label{fig:lamb-oseen-errors}
\end{figure}

Figure~\ref{fig:lamb-oseen-errors} illustrates the temporal evolution
of the instantaneous relative $L_2$ errors in $u$, $v$, and $p$. For all
three variables, the reconstruction errors are initially higher and
generally decrease as the vortex evolves. The pressure reconstruction
errors yielded by GN remain comparable to those of Baseline. By
contrast, TVN achieves the lowest errors for all three variables throughout
the time interval.

The time-averaged relative $L_2$ errors for the two analytical benchmarks
are summarized in Table~\ref{tab:basic-errors}. TVN exhibits superior
reconstruction performance in both cases, demonstrating its effectiveness in reconstructing unsteady flows with pronounced temporal variations.

\begin{table}[!htb]
	\centering
	\caption{Time-averaged relative $L_2$ errors (\%) for the analytical
		benchmarks.}
	\label{tab:basic-errors}
	\begin{tabular}{llcccc}
		\toprule
		Case & Method & $u$ & $v$ & $w$ & $p$\\
		\midrule
		Beltrami & Baseline & 4.52 & 4.32 & 4.32 & 10.5\\
		& GN       & 2.43 & 2.42 & 2.43 & 9.37\\
		& TVN      & 0.325 & 0.377 & 0.353 & 0.985\\
		\midrule
		Lamb--Oseen & Baseline & 0.0601 & 0.0709 & -- & 0.0593 \\
		& GN & 0.0386 & 0.0545 & -- & 0.0608 \\
		& TVN & 0.0144 & 0.0259 & -- & 0.0225 \\
		\bottomrule
	\end{tabular}
\end{table}

\FloatBarrier

\subsection{Cylinder flows with growing and decaying inlet velocities}
\label{sec:dfg-flows}

We next consider flow past a circular cylinder in the channel
configuration of the DFG benchmark~\cite{Schafer1996Cylinder}, with
time-dependent inlet conditions prescribed for the present study.
The channel has length $L=2.2\,\mathrm{m}$ and height
$H=0.41\,\mathrm{m}$. A cylinder of diameter $D=0.1\,\mathrm{m}$
is centered at $(0.2,0.2)\,\mathrm{m}$. No-slip conditions are imposed
on the channel walls and cylinder surface, and the outlet pressure
is set to zero. The fluid density and kinematic viscosity are
$\rho=1\,\mathrm{kg/m^3}$ and $\nu=10^{-3}\,\mathrm{m^2/s}$,
respectively. At the inlet, the transverse velocity is zero and the
streamwise velocity has the parabolic profile
\begin{equation}
u_{\mathrm{in}}(y,t)=\frac{4U(t)y(H-y)}{H^2},\qquad
v_{\mathrm{in}}(y,t)=0.
\label{eq:dfg-inlet}
\end{equation}

Two inlet amplitudes are considered over $0\le t\le T$, where
$T=3\,\mathrm{s}$:
\begin{equation}
\begin{aligned}
U_{\mathrm{decay}}(t)
&=U_{\max}\frac{e^{-t/\tau}-e^{-T/\tau}}{1-e^{-T/\tau}},\\
U_{\mathrm{growth}}(t)
&=U_b+(U_{\max}-U_b)\frac{e^{t/\tau}-1}{e^{T/\tau}-1},
\end{aligned}
\label{eq:dfg-amplitudes}
\end{equation}
where $U_{\max}=1.5\,\mathrm{m/s}$ is the maximum centerline
inlet speed, and $U_b=0.001\,\mathrm{m/s}$ is the background
centerline inlet speed for the growth cases. Here, $\tau$ denotes the inlet-velocity variation parameter, which determines
the rate of exponential growth or decay of the prescribed inlet velocity
and, consequently, the extent of temporal variation in the flow field.
Smaller values of $\tau$ correspond to more rapid changes in the inlet
velocity, with the most pronounced variations occurring near the onset of
decay or toward the end of growth.
For both cases examined in this section, $\tau$ is set to $0.25\,\mathrm{s}$.
For the decay cases, the initial flow field is obtained after a period of development at a constant centerline inlet speed of \(U_{\max}\). The inlet speed then gradually decreases to zero. For the growth cases, a small positive $U_b$
is introduced to establish a weak initial flow,
avoiding the near-zero reference-field norms encountered
when starting from rest.

\begin{figure}[!b]
	\centering
	\includegraphics[width=\textwidth,trim=0 0 0 3bp,clip]{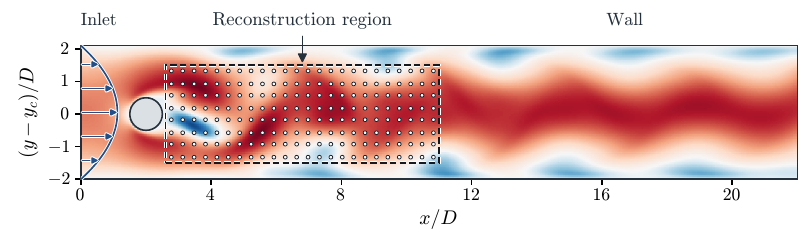}
	\caption{Cylinder-flow configuration and downstream reconstruction region.
		Points mark observation locations, and $y_c$ is the vertical
		coordinate of the cylinder center.}
	\label{fig:dfg-setup}
\end{figure}

The reference velocity and pressure fields are generated
by solving the incompressible Navier--Stokes equations
using DOLFINx~\cite{Baratta2023DOLFINx}.
Reconstruction is performed in the region
$0.26\le x\le1.10\,\mathrm{m}$ and
$0.05\le y\le0.35\,\mathrm{m}$ downstream of the cylinder.
Observations of $u$, $v$, and $p$ are collected at
192 fixed locations arranged on a $24\times8$ grid.
Figure~\ref{fig:dfg-setup} shows the flow configuration,
reconstruction region, and observation locations.
Reconstruction errors are computed on a
$168\times60$ grid that covers the same region.

\FloatBarrier

\subsubsection{Reconstruction of decaying flows}
\label{sec:dfg-decay}

\begin{figure}[!b]
\centering
\includegraphics[width=\textwidth,trim=0 3bp 0 2bp,clip]{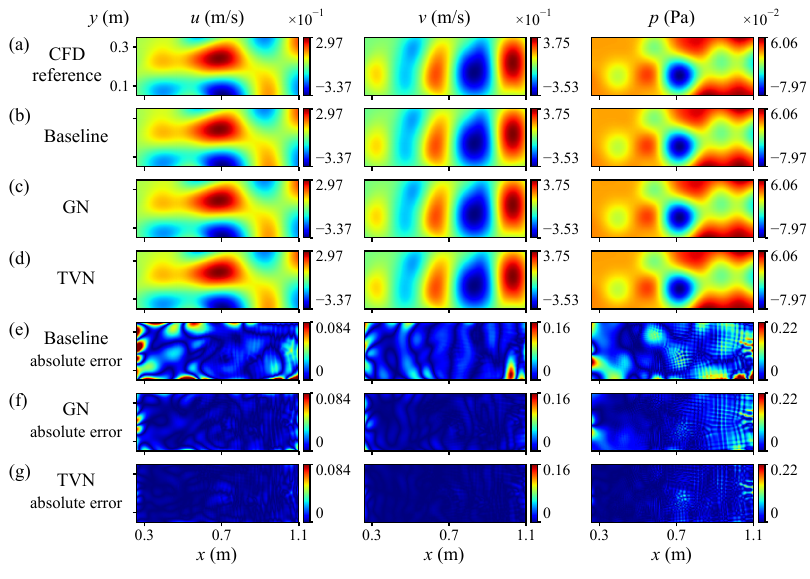}
\begingroup\linespread{1}\selectfont
\caption{Reconstruction of the decaying cylinder flow at $t=2.5\,\mathrm{s}$ and
$\tau=0.25\,\mathrm{s}$. Columns show $u$, $v$ and $p$.
Row (a) shows the CFD reference. Rows (b)--(d) show the Baseline, GN and TVN
predictions, and rows (e)--(g) show their pointwise absolute errors in the
same order.}
\label{fig:dfg-decay-fields}
\endgroup
\end{figure}

For the decaying flow at $\tau=0.25\,\mathrm{s}$, the time-averaged relative
$L_2$ errors for Baseline are $3.28\%$ in $u$, $2.96\%$
in $v$ and $1.83\%$ in $p$. Compared with GN, TVN reduces the error in $u$
from $0.813\%$ to $0.477\%$ and the error in $v$ from $0.757\%$ to $0.538\%$.
The largest relative reduction is in pressure, from $1.19\%$ to $0.417\%$.
Figure~\ref{fig:dfg-decay-fields} compares the CFD reference fields
with the reconstructions obtained using Baseline, GN and TVN,
together with their pointwise absolute errors at
$t=2.5\,\mathrm{s}$.
All three methods accurately reproduce the main flow
structures. TVN exhibits the lowest maximum absolute
errors for all three variables and reduces the pronounced
downstream pressure-error patterns observed with GN.

Although TVN improves the reconstruction accuracy at this instant, the
extent of its improvement over GN varies throughout the decay process.
During the early stage of decay, GN achieves slightly lower instantaneous
relative $L_2$ errors for both velocity components, whereas TVN achieves
the lowest errors for all three variables at nearly all subsequent time
instants. The advantage of TVN is particularly pronounced in pressure
reconstruction during the later stages of decay. As the magnitude of the
reference pressure field decreases, the relative pressure error becomes
increasingly sensitive to small absolute differences in the reconstructed
field. The relative pressure error with GN exhibits an overall increasing
trend and eventually exceeds that of Baseline. At the end of the decay
process, the relative pressure errors are $4.33\%$, $8.47\%$ and $0.73\%$
for Baseline, GN and TVN, respectively. The corresponding
instantaneous relative $L_2$ errors are included in the comparison across
different values of $\tau$ in Section~\ref{sec:temporal-scale}.

\subsubsection{Reconstruction of growing flows}
\label{sec:dfg-growth}

\begin{figure}[!htbp]
\centering
\includegraphics[width=\textwidth,trim=0 3bp 0 2bp,clip]{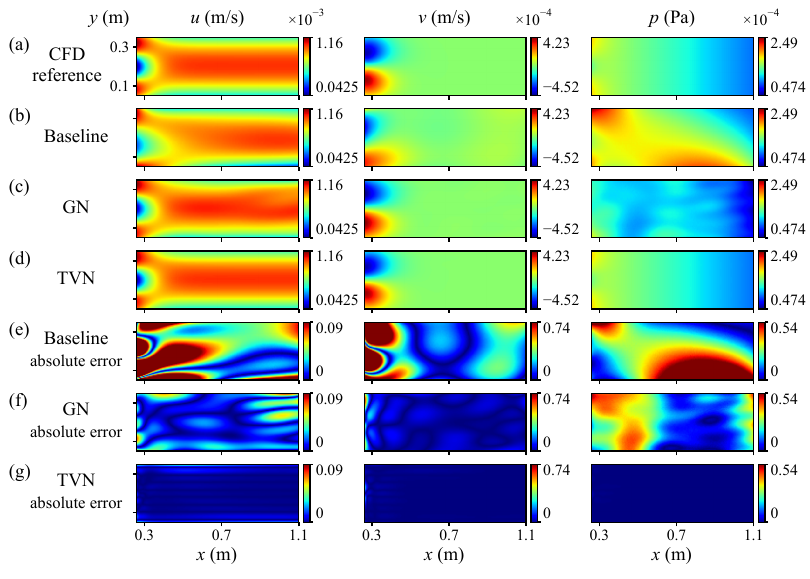}
\begingroup\linespread{1}\selectfont
\caption{Reconstruction of the growing cylinder flow at $t=0.1\,\mathrm{s}$,
$\tau=0.25\,\mathrm{s}$ and $U_b=0.001\,\mathrm{m/s}$.
Columns show $u$, $v$ and $p$. Row (a) shows the CFD reference.
Rows (b)--(d) show the Baseline, GN and TVN predictions, and rows
(e)--(g) show their pointwise absolute errors in the same order.}
\label{fig:dfg-growth-fields}
\endgroup
\end{figure}

For the growing-flow case at $\tau=0.25\,\mathrm{s}$,
the most pronounced improvement from GN to TVN
is observed in pressure reconstruction.
The time-averaged relative $L_2$ error in $p$
decreases from $3.16\%$ with GN to $0.0334\%$
with TVN, compared with $3.87\%$ for Baseline.
For the velocity components, GN reduces the errors
in $u$ and $v$ from $5.33\%$ and $26.3\%$
to $1.00\%$ and $2.83\%$, respectively,
while TVN further reduces them to $0.325\%$
and $1.13\%$.
Figure~\ref{fig:dfg-growth-fields} compares the CFD reference fields,
the reconstructions and their pointwise absolute errors at
$t=0.1\,\mathrm{s}$, during the early stage of flow growth.
Unlike Baseline and GN, TVN accurately captures the streamwise decrease in pressure.
The grid-averaged absolute pressure error with TVN is
$5.59\mathrm{e}{-}8\,\mathrm{Pa}$, compared with
$3.37\mathrm{e}{-}5\,\mathrm{Pa}$ for Baseline and
$2.07\mathrm{e}{-}5\,\mathrm{Pa}$ for GN.
TVN also achieves the lowest grid-averaged absolute errors
for both velocity components.

In contrast to the late-stage improvements observed in the decaying flow,
TVN substantially improves pressure reconstruction during the early stage of
growth. As the
flow strengthens, the differences in pressure reconstruction accuracy among
the three methods gradually diminish. By the end of growth, the relative
pressure errors are below $0.1\%$ for all three methods. The corresponding
instantaneous relative $L_2$ errors are shown in Section~\ref{sec:temporal-scale}.
The contrasting behavior of the two flows thus points to a particular
advantage of TVN over GN during stages characterized by small field magnitudes.

\FloatBarrier

\subsection{Effect of the inlet-velocity variation parameter}
\label{sec:temporal-scale}

The preceding cylinder-flow cases show that the improvement achieved by TVN
varies over the time interval, suggesting a possible dependence on the temporal
evolution of the flow. To further examine this relationship, we vary the
inlet-velocity variation parameter $\tau$ in Eq.~\eqref{eq:dfg-amplitudes} and
compare the reconstruction accuracy of the three formulations under different
growth and decay conditions.
Five values of $\tau$ are considered:
$1$, $0.5$, $0.25$, $0.125$, and $0.0625\,\mathrm{s}$. Within each series, the
initial and final inlet velocities and the observation locations are kept
unchanged.

\begingroup
\brokenpenalty=10000
As shown in Table~\ref{tab:dfg-time-mean}, the time-averaged relative $L_2$
errors for both decaying and growing flows generally increase as $\tau$ decreases.
\begin{table}[!t]
\centering
\caption{Time-averaged relative $L_2$ errors (\%) for the cylinder flows at
epoch 3000. Each entry gives equal weight to all 1500 evaluated times.}
\label{tab:dfg-time-mean}
\small
\renewcommand{\arraystretch}{1.00}
\setlength{\tabcolsep}{2.4pt}
\begin{tabular}{@{}lc*{9}{c}@{}}
\toprule
& & \multicolumn{3}{c}{Baseline} & \multicolumn{3}{c}{GN} & \multicolumn{3}{c@{}}{TVN} \\
\cmidrule(lr){3-5}\cmidrule(lr){6-8}\cmidrule(l){9-11}
& $\tau$ (s) & $u$ & $v$ & $p$ & $u$ & $v$ & $p$ & $u$ & $v$ & $p$ \\
\midrule
Decaying inlet & 1 & 2.86 & 4.14 & 0.884 & 0.685 & 1.01 & 0.369 & 0.448 & 0.832 & 0.167 \\
& 0.5 & 2.76 & 3.07 & 1.06 & 0.697 & 0.766 & 0.737 & 0.427 & 0.620 & 0.292 \\
& 0.25 & 3.28 & 2.96 & 1.83 & 0.813 & 0.757 & 1.19 & 0.477 & 0.538 & 0.417 \\
& 0.125 & 4.54 & 3.65 & 3.21 & 1.08 & 0.992 & 2.35 & 0.535 & 0.558 & 0.517 \\
& 0.0625 & 6.72 & 5.83 & 4.09 & 1.32 & 1.17 & 1.90 & 0.674 & 0.615 & 0.522 \\
\midrule
Growing inlet & 1 & 1.02 & 10.9 & 0.0497 & 0.196 & 1.29 & 0.0336 & 0.0666 & 1.19 & $4.78\mathrm{e}{-}3$ \\
& 0.5 & 2.08 & 17.3 & 0.0798 & 0.384 & 1.69 & 0.0754 & 0.0804 & 0.915 & $5.56\mathrm{e}{-}3$ \\
& 0.25 & 5.33 & 26.3 & 3.87 & 1.00 & 2.83 & 3.16 & 0.325 & 1.13 & 0.0334 \\
& 0.125 & 6.85 & 65.8 & 9.37 & 1.52 & 4.97 & 71.8 & 0.645 & 1.55 & 0.0977 \\
& 0.0625 & 10.0 & 89.7 & 49.0 & 3.49 & 7.67 & 88.4 & 0.625 & 2.16 & 0.129 \\
\bottomrule
\end{tabular}
\end{table}
Nevertheless, TVN yields the lowest errors for all three variables across all
five values of $\tau$ in both decaying and growing flows.
Figure~\ref{fig:dfg-timescale} further quantifies the error reductions achieved
by TVN relative to GN.
\begin{figure}[!t]
\centering
\includegraphics[width=.98\textwidth,trim=0 10bp 0 8bp,clip]{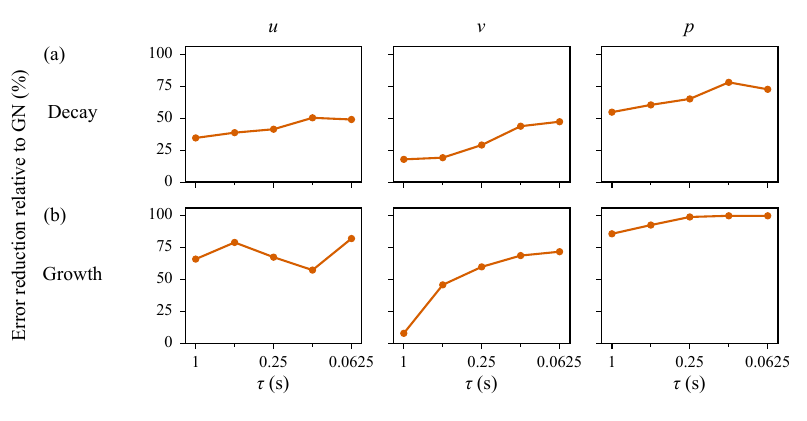}
\setlength{\abovecaptionskip}{3pt}
\caption{Percentage reduction in time-averaged relative $L_2$ error
achieved by TVN compared with GN, computed as
$100(1-\overline{e}_{\mathrm{TVN}}/\overline{e}_{\mathrm{GN}})$.
Here $\overline{e}$ denotes the relative $L_2$ error averaged over evaluation times. Rows (a) and (b) correspond to cylinder flows with decaying and growing
inlet velocities, respectively. The columns show $u$, $v$ and $p$.}
\label{fig:dfg-timescale}
\end{figure}
For the decaying flows, these reductions generally become
more pronounced as the inlet decay becomes more rapid. For example, the
reduction in $v$ increases from $17.8\%$ at $\tau=1\,\mathrm{s}$ to $47.2\%$
at $\tau=0.0625\,\mathrm{s}$.
For the growing flows, a more pronounced
difference between GN and TVN is observed in pressure reconstruction. The
pressure error of GN increases sharply as the inlet growth becomes more rapid,
reaching $71.8\%$ and $88.4\%$ at $\tau=0.125\,\mathrm{s}$ and
$0.0625\,\mathrm{s}$, respectively, both exceeding the corresponding Baseline
errors. In contrast, the corresponding TVN errors are only $0.0977\%$ and
$0.129\%$. As $\tau$ decreases from $1$ to $0.0625\,\mathrm{s}$, the error
reductions achieved by TVN relative to GN increase from $85.79\%$ to $99.85\%$ for $p$ and from $8.04\%$ to $71.81\%$ for $v$.\par
\endgroup

\begin{figure}[!b]
\centering
\includegraphics[width=.95\textwidth,trim=0 10bp 0 8bp,clip]{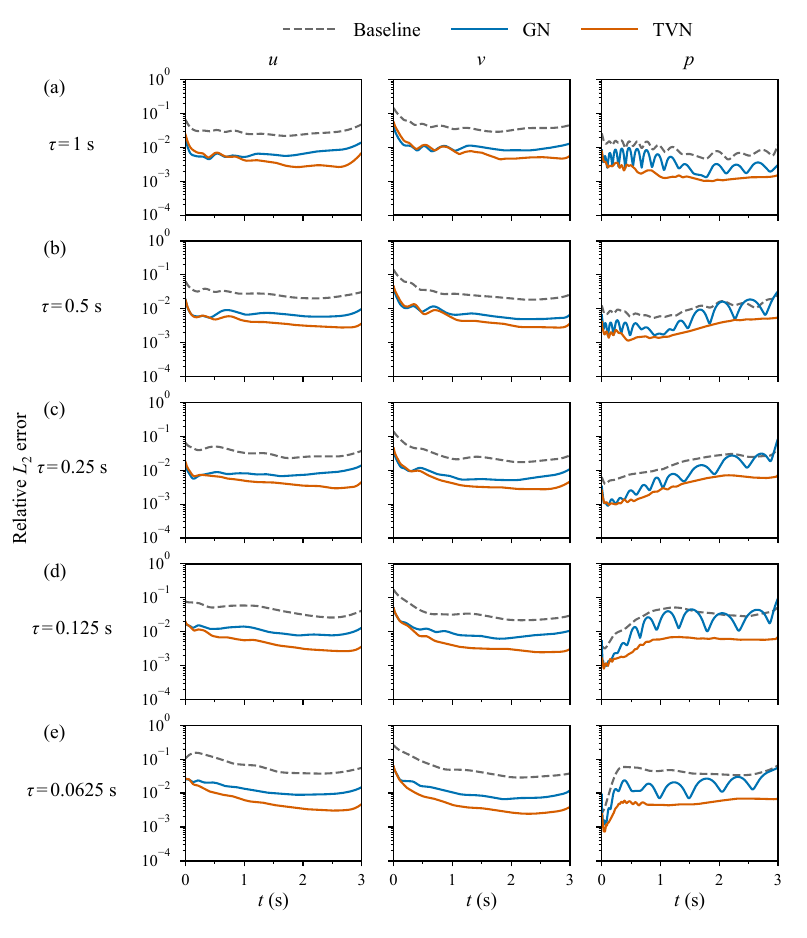}
\setlength{\abovecaptionskip}{4pt}
\caption{Instantaneous relative $L_2$ errors for the decaying cylinder flows at
epoch 3000. Rows (a)--(e) correspond to $\tau=1$, $0.5$, $0.25$, $0.125$
and $0.0625\,\mathrm{s}$, respectively. Columns show $u$, $v$ and $p$.
}
\label{fig:dfg-decay-all}
\end{figure}

\begin{figure}[!t]
\centering
\includegraphics[width=.95\textwidth,trim=0 11bp 0 9bp,clip]{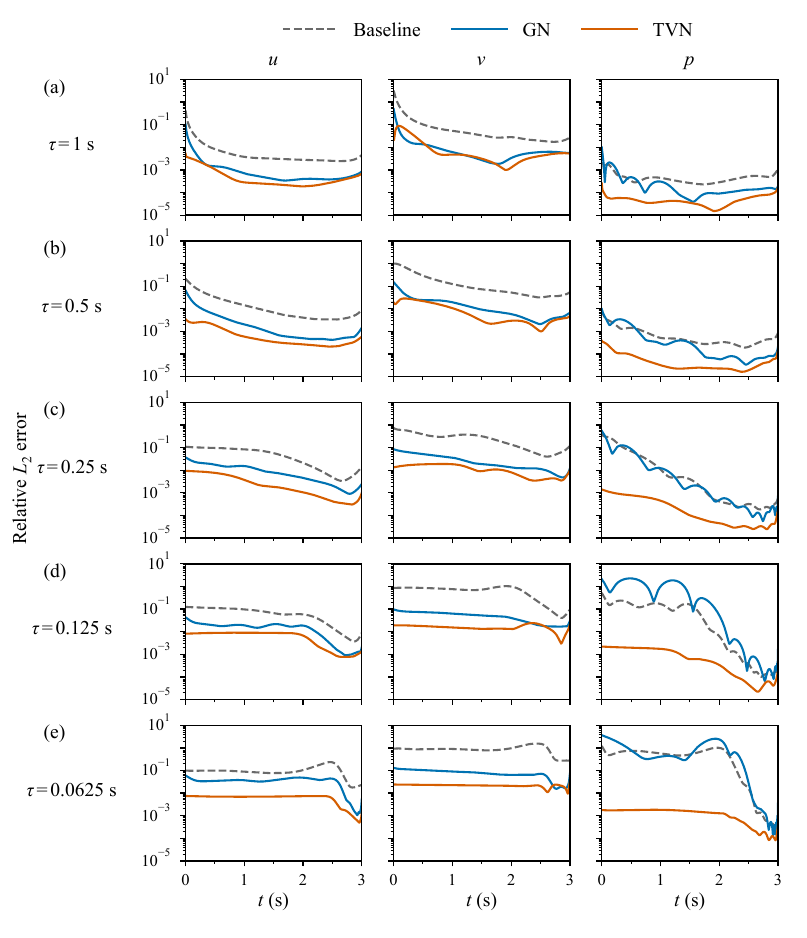}
\setlength{\abovecaptionskip}{3pt}
\caption{Instantaneous relative $L_2$ errors for the growing cylinder flows
with $U_b=0.001\,\mathrm{m/s}$ at epoch 3000. Rows (a)--(e) correspond to
$\tau=1$, $0.5$, $0.25$, $0.125$ and $0.0625\,\mathrm{s}$, respectively.
Columns show $u$, $v$ and $p$.
}
\label{fig:dfg-growth-all}
\end{figure}

\enlargethispage{0.5\baselineskip}
Figures~\ref{fig:dfg-decay-all} and~\ref{fig:dfg-growth-all} show how the
temporal distribution of these improvements varies with $\tau$, with row (c)
in each figure corresponding to the cases examined in
Section~\ref{sec:dfg-flows}. For the decaying flows, the initial interval
during which GN yields lower velocity errors than TVN becomes shorter as
$\tau$ decreases. For the growing flows, TVN's advantage over GN in pressure
reconstruction during the early stages becomes more pronounced at smaller
$\tau$.

\FloatBarrier

Taken together, the results reveal the limitations of GN for flows with rapid variations, with pressure reconstruction errors in some
growing-flow cases exceeding those of Baseline. In contrast, TVN achieves the
lowest time-averaged relative $L_2$ errors across the investigated cases, with
its advantage over GN generally increasing as the inlet velocity variation
becomes more rapid. Since the initial and final inlet velocities are held fixed, this trend suggests that TVN can offer greater benefits
for flows exhibiting more pronounced temporal variations.

\FloatBarrier
\section{Role of time-dependent statistics in flow reconstruction}
\label{sec:cross-case-discussion}

The preceding results show that the improvement achieved
by TVN varies across flow cases and different stages of
their temporal evolution. To better understand these
differences, we discuss two possible explanations for the improved performance of TVN: its effect
on the network output representation and the implicit
time-dependent weighting of physical errors in the data loss.

We first consider the effect on the network output representation.
By using the instantaneous mean and standard deviation of each field
component, TVN places the network targets across different variables
and time instants on comparable numerical scales.
Previous work by Le-Duc et al.~\cite{LeDuc2024hnPINN} employed a fixed
output-scaling parameter to regulate loss-gradient magnitudes and
alleviate ill-conditioning of the loss landscape.
In contrast, TVN adjusts the output scales according to time-dependent
statistics derived from sparse observations.
For the Beltrami flow, its space--time separable structure allows TVN
to remove the time-varying amplitude factors from the normalized targets,
leaving the network to learn fixed spatial structures.
For the Lamb--Oseen vortex and DFG cylinder flows, although the spatial
structures evolve over time, TVN maintains comparable target scales
while preserving this evolution, which may contribute to the improved
reconstruction accuracy.

The second effect concerns the implicit weighting of
observational errors in the data loss.
Previous variable-scaling approaches employ prescribed, fixed
scaling factors that can affect the effective weighting of
PINN loss terms~\cite{Wu2024VLT,Ko2025VSPINN}.
In contrast, TVN introduces time-dependent weights
determined by the instantaneous statistics of sparse
observations, allowing the weighting of observational
errors for each field component to vary with the evolving flow.
As shown by Eqs.~\eqref{eq:global-loss}
and~\eqref{eq:tvn-data-loss}, the ratio of the
implicit weights assigned by TVN and GN to the
same squared physical error in component $q_k$ is
\begin{equation}
	\frac{w_{\mathrm{TVN},k}(t_n^d)}
	{w_{\mathrm{GN},k}}
	=
	\left[\frac{s_{q_k}}{s_{q_k}(t_n^d)}\right]^2,
\end{equation}
where $s_{q_k}$ and $s_{q_k}(t_n^d)$ denote the global
and instantaneous standard deviations, respectively.
While GN assigns a constant weight to each field
component, TVN adjusts the weight at each observation time.
When the instantaneous standard deviation is smaller
than the global value, TVN assigns greater weight
to the corresponding physical error.
This may help explain the improved reconstruction
accuracy during late decay and early growth,
as shown in Figs.~\ref{fig:dfg-decay-all}
and~\ref{fig:dfg-growth-all}.
\section{Conclusions}
\label{sec:conclusions}

This study extends the GN framework to a time-varying
formulation for physics-informed reconstruction of unsteady flows from
spatially sparse, time-resolved observations.
Unlike GN, which uses fixed statistical scales
over the entire observation interval, TVN employs
time-dependent means and standard deviations to normalize
the network outputs. This transformation modifies both the
network output representation and the implicit weighting
of data errors across time. The corresponding time
derivatives of the velocity statistics are incorporated
into the Navier--Stokes residuals to maintain consistency
with the governing equations.

Numerical experiments on the Beltrami flow, Lamb--Oseen
vortex, and cylinder flows with growing and decaying inlet
velocities demonstrate the effectiveness of TVN in
improving reconstruction accuracy. The results reveal
the limitations of GN under rapid temporal variations,
particularly in pressure reconstruction when the inlet velocity
increases rapidly. In contrast, TVN achieves
lower reconstruction errors across the investigated
cases, and its advantage over GN generally increases with the degree of temporal variation in the flow field. These improvements are particularly evident
during weak-flow stages, including early growth and
late decay.

However, these benefits should be considered in relation
to the characteristics of the flow.
For flows with limited temporal variation, GN may already
provide adequate scaling, leaving less room for improvement
through TVN. Conversely, rapidly evolving flows place
greater demands on the accurate estimation of time-dependent
statistics, particularly their temporal derivatives.
Errors in these derivatives may propagate into the momentum
residuals and affect the accuracy of the physical constraints.
Future work could focus on clarifying, through theoretical analysis, how
time-dependent output scaling and the associated implicit weighting of
observational errors affect PINN optimization and reconstruction accuracy.
The straightforward implementation of TVN and its compatibility with
standard PINN architectures also provide a practical basis for investigating
its applicability to a broader range of flow-reconstruction problems.

\section*{CRediT authorship contribution statement}
\textbf{Shengbo Li:} Conceptualization, Investigation, Methodology, Visualization, Writing -- original draft, Writing -- review \& editing.
\textbf{Yuanjun Dai:} Conceptualization, Formal analysis, Funding acquisition, Methodology, Supervision, Validation, Writing -- review \& editing.
\textbf{Dilong Guo:} Data curation, Investigation, Software, Validation.
\textbf{Dawei Chen:} Data curation, Investigation, Resources, Validation.
\textbf{Prasert Prapamonthon:} Formal analysis, Investigation, Methodology, Validation.
\textbf{Zhenxu Sun:} Conceptualization, Funding acquisition, Project administration, Resources, Supervision, Writing -- review \& editing.

\section*{Declaration of competing interest}
The authors declare that they have no known competing financial interests or personal relationships that could have appeared to influence the work reported in this paper.

\section*{Acknowledgements}
This work was supported by the National Natural Science Foundation of China (Grant Nos.~U2569212 and 12602445).

\appendix

\section{Temporal differentiation of normalization statistics}
\label{app:statistics}

The temporal derivatives of the normalization statistics required by
Eq.~\eqref{eq:tvn-ns-residual} are estimated using Savitzky--Golay
(SG) differentiation~\cite{Savitzky1964} or cubic smoothing
splines~\cite{Dierckx1975}. In the TVN runs, we use cubic smoothing
splines for the DFG decay cases and SG differentiation for all
other cases.

With SG, the statistics at each observation time are retained for
normalization and recovery of the physical fields. Local polynomial
fits provide the temporal derivative estimates. Smoothing splines balance fidelity to the sampled statistics with temporal smoothness, providing a smooth representation for derivative evaluation. The
fitted functions are used for normalization and field recovery, and
their analytical derivatives are used in the momentum residuals.

In the spline approach, the standard deviation is reconstructed by
exponentiating its fitted logarithm to ensure positivity. The momentum
residuals use temporal derivatives of the velocity statistics. The
pressure statistics are used for normalization, and pressure enters
the residuals through its spatial gradient.

\section{Training configurations}
\label{app:training}
\setcounter{table}{0}
\renewcommand{\theHtable}{\theHsection.\arabic{table}}

All test cases use fully connected networks with hyperbolic
tangent activations and the SOAP optimizer~\cite{Vyas2025SOAP}.
The data and PDE loss weights are both set to 1, and the random seed
is set to 42.
At each time instant used for training, we use Latin hypercube sampling~\cite{Wu2023Sampling} to select the spatial coordinates of the
PDE collocation points within the reconstruction domain.
All cases use a PDE batch size of 4096.
Table~\ref{tab:hyperparameters}
summarizes the network architectures and main training hyperparameters.

\begin{table}[!htb]
    \centering
    \caption{Network architectures and training hyperparameters
    for the four test cases.}
    \label{tab:hyperparameters}
    \small
    \setlength{\tabcolsep}{3pt}
    \begin{tabular}{@{}lcccc@{}}
        \toprule
        Hyperparameter & Beltrami & Lamb--Oseen & DFG (decay) & DFG (growth) \\
        \midrule
        Hidden layers & 6 & 6 & 10 & 6 \\
        Neurons per layer & 64 & 64 & 64 & 64 \\
        Scheduled epochs & 1000 & 1000 & 3000 & 3000 \\
        Initial learning rate & $10^{-5}$ & $10^{-5}$ & $10^{-4}$ & $10^{-4}$ \\
        PDE collocation points & 250,100 & 300,200 & 600,000 & 600,000 \\
        \bottomrule
    \end{tabular}
\end{table}

The learning rate is updated once per epoch according to
\begin{equation}
    \eta_n=\eta_0\gamma^n,
    \label{eq:learning_rate_decay}
\end{equation}
where $\eta_0$ is the initial learning rate, $\gamma$ is
the decay factor, and $n$ is the number of completed epochs.
All cases use $\gamma=0.999$.
Within each DFG series, the settings in
Table~\ref{tab:hyperparameters} are fixed across the investigated
values of $\tau$.

\FloatBarrier

\section*{Data availability}
Data will be made available on request.
The code will be available at \url{https://github.com/hemol8433-cell/TVN-PINN} soon.

\bibliographystyle{elsarticle-num-jcp-links}
\begingroup
\urlstyle{same}
\bibliography{references}
\endgroup

\end{document}